\documentclass[10pt,conference]{IEEEtran}

\usepackage{cite}
\usepackage{amsmath}
\usepackage{graphicx}
\usepackage{array}
\usepackage{booktabs}
\usepackage[table]{xcolor}
\usepackage{tcolorbox}
\usepackage[hidelinks]{hyperref}

\newtcolorbox{rqbox}{colback=black!4,colframe=black!30,
  boxrule=0.4pt,arc=2pt,left=5pt,right=5pt,top=4pt,bottom=4pt,
  before skip=5pt,after skip=5pt}
\newcommand{\rqsummary}[2]{%
  \begin{rqbox}\small\textbf{#1 summary.} #2\end{rqbox}}

\begin{document}
\bstctlcite{IEEEreferencecontrol}

\title{J2KMigBench: Evaluating LLMs on Java-to-Kotlin Migration in Real-World Repositories}

\author{
  \IEEEauthorblockN{Moshood A. Fakorede, Marcoantoni Rubio-Gonzalez, Umar Farooq}
  \IEEEauthorblockA{Louisiana State University\\
  mfakor1@lsu.edu, mrubio9@lsu.edu, ufarooq@lsu.edu}
}

\maketitle

\begin{abstract}
Migrating Java to Kotlin requires preserving behavior and interfaces within a working repository. Existing callers, build configurations, and tests constrain translation. Java/Kotlin interoperability also allows partial and incomplete migrations to keep passing tests. A migration is incomplete if it does not replace every requested Java file with its Kotlin counterpart. We present J2KMigBench, a benchmark drawn from real migration pull requests. Each task combines the original Java, a specification grounded in the source and pull request, and an offline build environment with the developer's Kotlin withheld from the agent. From 383 candidate pull requests, environment and task checks yield 31 evaluable tasks across six repositories and 167 target files. We evaluate Gemini~3.8 Flash and GPT-6.1 Terra using OpenHands under identical task budgets. Resolution requires compilation, preservation of stable baseline tests, and conversion of every requested file. Gemini resolves 25 tasks (80.6\%) and Terra 26 (83.9\%), at mean model costs of \$1.25 and \$0.15. Six patches compile and preserve the tests while converting at most one target file. Gemini converts more files overall and is closer to the developer's Kotlin on shared targets, with mean token edit similarity of 0.57 against Terra's 0.53. Analysis of selected Kotlin constructs reveals different null-handling and accessor choices without establishing a ranking of idiomaticity. The benchmark exposes incomplete conversions and caller incompatibilities that build success or reference similarity alone would miss.
\end{abstract}


\section{Introduction}
\label{sec:intro}

Google's Kotlin-first approach to Android development, announced in 2019, prioritizes Kotlin in new tools, libraries, and documentation~\cite{androidkotlinfirst}. Projects with existing Java code can adopt Kotlin incrementally because Java interoperability and support for JVM tools were design goals of Kotlin~1.0~\cite{kotlin10}. Android tooling is following the same path. Lint checks are now being incrementally written in or migrated to Kotlin~\cite{fakorede2026farllmsgeneratingandroid}, while static analyses such as AutoComply examine both Java and Kotlin apps for Android Auto compliance violations~\cite{autocomply}. In a study of 98 developers who had migrated Android code, Martinez and Gois Mateus~\cite{martinez2022migration} identified null safety and extension functions as reasons for choosing Kotlin.

Migrating a file requires preserving its behavior and compatibility with unchanged callers. Participants in the study reported correcting nullability and making automatically converted code more idiomatic~\cite{martinez2022migration}. Oliveira et al.~\cite{oliveira2020adoption} also identified difficulties integrating Java and Kotlin. Duolingo recommended one file per pull request and separate steps for conversion, compilation fixes, and idiomatic refactoring~\cite{duolingo-blog}. Compatibility can extend beyond the repository's own callers. When Square replaced 25,000 lines of Java in OkHttp~4, it preserved Java-source and binary compatibility and retained the original tests~\cite{square2019okhttp}. An evaluation of migration should therefore place generated Kotlin back into its project and exercise the interfaces used by existing code.

Compiler feedback and repair are also part of industrial conversion workflows. Meta's Kotlinator adds more than 200 steps around the standard converter, including preprocessing and build-error repair~\cite{meta-j2k-blog}, while Lyft combines module conversion with common repairs and team review~\cite{lyft2025migration}. A coding agent can perform these steps, but its final patch still needs independent checks. Because Java and Kotlin can coexist, leaving the Java untouched can preserve every test without completing the requested migration. Reference similarity has a different limitation, as code that resembles a developer's implementation need not have the same execution outcome~\cite{manyshot}.

Existing Java migration benchmarks study language-version upgrades~\cite{jmigbench,migrationbench}. J2KMigBench instead evaluates in-place Java-to-Kotlin conversion using real pull requests to define the target files. We reconstruct each project's original Java revision in an offline environment and provide a task specification grounded in its source and PR metadata. An OpenHands agent works within that repository, with the developer's Kotlin withheld. Fresh containers establish the test baseline and evaluate the submitted patch. We check every requested conversion and use the developer's Kotlin to examine similarity and selected aspects of Kotlin usage.

We frame the evaluation around two questions.
\begin{itemize}
  \item \textbf{RQ1.} How often does the agent complete an in-place migration while compiling and preserving the existing tests, and what does it cost?
  \item \textbf{RQ2.} How similar is the agent's Kotlin to the developers' implementations, and how does its use of selected Kotlin idioms differ?
\end{itemize}

\noindent\textbf{Contributions.} (1) \emph{Realistic repository-level migration tasks.} To our knowledge, J2KMigBench is the first benchmark of in-place, repository-level Java-to-Kotlin migration drawn from real pull requests, with specifications grounded in PRs and Java source. (2) \emph{Reproducible, execution-based validation.} Each task has a pre-built offline environment and is judged by compilation, a twice-run test baseline, and conversion of every target file. We enforce leakage controls (no network, single-commit history, no access to the fix) and record trajectories and provider-reported cost. (3) \emph{Evaluation beyond superficial translation quality.} We compare two LLMs with the developers' Kotlin on execution, similarity, and idiomaticity indicators, and use concrete examples to examine what passing tests leave unchecked.

\noindent We make the dataset, harness, and trajectories available at \url{https://anonymous.4open.science/r/j2kmigbench-A5CE/}.

\begin{figure*}[t]
  \centering
  \setlength{\abovecaptionskip}{2pt}
  \includegraphics[width=\textwidth]{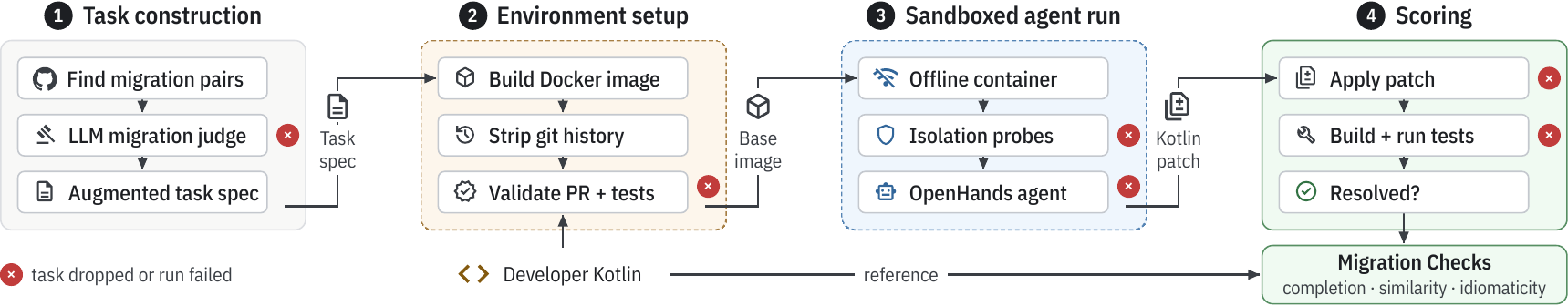}\par
  \caption{An Overview of our Benchmark Construction and Evaluation Pipeline.}
  \label{fig:pipeline}
  \vspace{-8pt}
\end{figure*}

\section{Migration Task}
\label{sec:background}

\noindent\textbf{Task instance.} We represent migration task $i$ as
\[
I_i=(R_i,M_i,E_i,\sigma_i),\qquad
M_i=\{(j_\ell,k_\ell)\}_{\ell=1}^{m_i}.
\]
Here $R_i$ is the repository at the PR's base commit, and $M_i$ contains $m_i$ pairs of target Java paths $j_\ell$ and expected Kotlin paths $k_\ell$. The offline environment $E_i$ supplies the toolchain, dependencies, and build and test commands, while $\sigma_i$ is the informal task specification. The PR's head supplies the developer's Kotlin reference, which is withheld from the agent.

\noindent\textbf{Migration output.} The agent produces a patch $\Delta_i$ to replace the target Java files with Kotlin in the same modules and source sets. Other repository code remains available as context. For execution, the evaluator excludes designated characterization-test files to obtain $\Delta_i^{\mathrm{eval}}$. Successful application yields $R'_i=\operatorname{apply}(R_i,\Delta_i^{\mathrm{eval}})$. Structural completion is checked on the submitted patch $\Delta_i$.

\noindent\textbf{Preservation objective.} For the same inputs and environmental conditions, a migration should preserve return values, exceptions, side effects, and interfaces used by Java or Kotlin callers. Kotlin properties generate accessors, and annotations such as \texttt{@JvmStatic} and \texttt{@JvmField} control how Java callers access members~\cite{kotlininterop}. Syntactically valid Kotlin can therefore fail when integrated with its callers.

\noindent\textbf{Empirical resolution.} Let $B_i,T_i,C_i\in\{0,1\}$ indicate successful compilation, preservation of stable baseline tests, and completion of all target conversions. Resolution is $r_i=B_iT_iC_i$ for an admitted patch and $r_i=0$ otherwise. Section~\ref{sec:metrics} defines admission and these checks. A resolved task has $r_i=1$, but existing tests may miss behavioral changes. We assess similarity and idiomaticity indicators separately.

\section{Experimental Setup}
\label{sec:method}

Figure~\ref{fig:pipeline} shows task construction, isolated agent execution, and evaluation.

\subsection{Environment construction and task selection}
\label{sec:set}

\textbf{PR discovery.} We mine GitHub histories for Java-to-Kotlin renames and Java deletions paired with Kotlin additions sharing a filename stem. We link commits to PRs through the GitHub API, deduplicate records, and group conversions by PR. We select 383 candidate PRs from 33 repositories and reconstruct their base revisions with the original dependencies, callers, and tests.

\textbf{Environment preparation.} We build \texttt{linux/amd64} Docker images with each project's toolchain. Verification resolves revisions, runs builds and tests online, removes build outputs while retaining dependency caches, and repeats execution offline. It also checks history and network isolation. Eighteen candidates have unresolved PR or commit references and one image build fails, leaving 364 images. Execution verification succeeds for 155, of which 154 are published across 13 repositories. We set aside four Maven instances and use the 150 Gradle instances, for which the runner derives build and test commands.

\textbf{Migration intent.} We use Claude Haiku~5.5 to classify PRs from their text, labels, commit summaries, changed-file metadata, and detected file pairs. It labels 102 as migrations, 43 as non-migrations, and five as needing review. Fifteen positively labeled instances convert only test files, leaving 87.

\textbf{Selection.} Two instances fail specification checks. From the remaining 85, we select 40 tasks across eight repositories, with at most 25 targets per task. The development pilot and Thunderbird for Android, whose builds exceed our time budget, are excluded. Fresh two-run baselines reject six SkyHanni tasks that fail both builds and three lukosBot2 tasks with no stable passing tests. This leaves 31 tasks from six repositories and 167 targets. Each task averages 5.4 target files (median 3, range 1 to 25) and 237 sLOC of Java to convert (median 150), excluding blank lines and comments.

\subsection{Task specification}
\label{sec:spec}

We state the expected behavior before conversion, following calls for explicit coding intent~\cite{lahiri2026intentformalizationgrandchallenge} and evidence from SpecTra that source-derived specifications can improve translation~\cite{nitin2025spectraenhancingcodetranslation}. The original Java defines the behavior and interfaces to preserve.

Following SWE-Bench Pro~\cite{swebenchpro}, task descriptions contain a \emph{problem statement}, behavioral and API \emph{requirements}, and an \emph{interface} of visible declarations and target paths. We use Claude Haiku~5.5 to generate the statement from PR metadata and the other fields from that metadata and the original Java. Interface entries retain Java signatures.

We automatically match requirement quotations to PR text or Java source and interface declarations to their mapped Java files. Tasks have medians of 13 requirements and 15 interface entries. Specifications average 1,798 tokens (median 1,111).

\subsection{Model selection and agent configuration}
\label{sec:agent}

We select Gemini~3.8 Flash and GPT-6.1 Terra based on their reported Android Bench results~\cite{androidbench} and run both on the same tasks (Section~\ref{sec:set}) with one OpenHands configuration.

We use the OpenHands~\cite{wang2025openhandsopenplatformai} Software Agent SDK v1.60.2 with terminal, file-editing, and task-tracking tools. The prompt asks agents to analyze behavior, write characterization tests against Java, convert in dependency order, and check builds, tests, and completion, but does not enforce these steps. It forbids editing existing tests and build configuration. No additional Kotlin skill is supplied.

The OpenRouter identifiers are \texttt{google/\allowbreak gemini-3.8-flash} and \texttt{openai/\allowbreak gpt-6.1-terra}. Requests are non-streaming Chat Completions with three retries and a 1,200-second timeout. Temperature, top-$p$, top-$k$, seed, output-token limits, and reasoning effort use service defaults, and their effective values are not recorded.

We run each model once per task. A run is capped at 250 iterations and three hours of wall-clock time, and each tool call is limited to 20 minutes. We enable stuck detection and do not condense context. A gateway records provider-reported usage and refuses new requests once cost reaches \$2. The call that crosses the threshold can exceed it.

The container holds one synthetic commit with no remotes, prior history, or developer Kotlin, and startup probes check history and network isolation. Requests pass through the gateway, which holds the API key. We retain prompts, settings, trajectories, patches, evaluations, and usage ledgers. Costs cover model calls only.

\subsection{Validation and metrics}
\label{sec:metrics}

We run $R_i$ twice in fresh containers of $E_i$ and keep the tests that pass in both runs as $\mathcal{T}_i$, after normalizing selected parameter values and object addresses in test identifiers. A task is eligible when both builds succeed and $\mathcal{T}_i$ is not empty. A patch is admitted when it is not empty, our checks find no edits to existing tests, and it applies in a fresh offline container. We exclude agent-written files with the characterization-test prefix to obtain $\Delta_i^{\mathrm{eval}}$. Build-file edits are flagged without automatic rejection.

We exclude two flaky time-related tests in k-random's \texttt{FutureOrPresentAnnotationHandlerTest} from all nine task baselines.

\textbf{Execution and completion.} We define four binary task outcomes.
\begin{itemize}
  \item \textbf{Build success} ($B_i$) is 1 if the patched project's main code builds. This step does not compile test sources.
  \item \textbf{Test preservation} ($T_i$) is 1 if every test in $\mathcal{T}_i$ passes. Missing, skipped, or failing results count as regressions, including test-compilation failures.
  \item \textbf{Migration completion} ($C_i$) is 1 if the submitted patch deletes or renames every $j_\ell$ and includes its expected Kotlin counterpart $k_\ell$.
  \item \textbf{Resolution} ($r_i$) is 1 if the patch is admitted and $B_i=T_i=C_i=1$.
\end{itemize}
Each rate is $100\sum_{i=1}^{N}X_i/N$ for $X\in\{B,T,C,r\}$, with $N=31$ after baseline exclusions. File completion is the share of the 167 requested pairs converted across all tasks.

\textbf{Cost and time.} We aggregate provider charges, model calls, and elapsed time across resolved and unresolved runs. Time runs from worker start to termination, excluding image preparation, baselines, and evaluation.

\textbf{Similarity.} We remove comments, \texttt{package} and \texttt{import} lines from converted targets and developer references, dropping references with no remaining tokens. Token edit similarity is $1-d(A,D)/\max(|A|,|D|)$, where $A,D$ are token sequences, each string literal is one token, and $d$ is Levenshtein distance. Token overlap is the Dice coefficient of 4-gram multisets. AST node-type similarity applies the edit formula to preorder sequences of named node types from tree-sitter-kotlin, ignoring names and literal values. AST comparisons require error-free parses of both files. We report unweighted file means and medians, and compare models on shared converted files as well as their full sets.

\textbf{Idiomaticity indicators.} We examine null handling and property representation because developers report difficulties with both during migration~\cite{martinez2022migration,oliveira2020adoption}. Safe calls (\texttt{?.}) and Elvis expressions (\texttt{?:}) are documented Kotlin idioms~\cite{kotlinidioms}. On shared parseable files, excluding added tests, we count these constructs alongside \texttt{!!}, \texttt{lateinit}, \texttt{@Suppress}, and precondition calls named \texttt{require}, \texttt{requireNotNull}, or \texttt{checkNotNull}. Accessor-named functions match \texttt{get}, \texttt{set}, or \texttt{is} followed by a capital letter. This rule does not check whether a property could replace the function.

More Elvis expressions may reflect different nullability choices, and interfaces may require explicit accessors. We compare counts with developer references to locate differences for inspection. Calling a use non-idiomatic requires checking behavior, API obligations, and alternatives.

\section{Evaluation Results}
\label{sec:results}

\begin{table}[t]
\centering
\caption{Outcomes and model usage across all 31 tasks, including unresolved runs.}
\label{tab:main}
\begin{tabular}{@{}lrr@{}}
\toprule
Measure & Gemini & Terra \\
\midrule
Build succeeds & 29 (93.5\%) & 31 (100\%) \\
Stable baseline tests preserved & 27 (87.1\%) & 30 (96.8\%) \\
Completion check passes & 27 (87.1\%) & 27 (87.1\%) \\
Resolved (all three checks) & 25 (80.6\%) & 26 (83.9\%) \\
File pairs converted (of 167) & 141 (84.4\%) & 129 (77.2\%) \\
\midrule
Model cost, total & \$38.85 & \$4.73 \\
Model cost per task, average & \$1.25 & \$0.15 \\
Model calls per task, average & 131 & 31 \\
Agent time per task, average (min) & 24.9 & 27.8 \\
\bottomrule
\end{tabular}
\vspace{-12pt}
\end{table}

We report both models on the same 31 tasks using the configuration in Section~\ref{sec:agent}.

\subsection{RQ1. Resolution and cost}

Gemini resolves 25 tasks (80.6\%) and Terra 26 (83.9\%). Both resolve 21, with four resolved only by Gemini and five only by Terra. Table~\ref{tab:main} reports outcomes and usage after the baseline exclusions in Section~\ref{sec:metrics}.

Terra preserves the tests in 30 tasks, but four runs declare completion while leaving almost all targets unconverted. Gemini converts more files overall, 141 against 129, despite resolving one fewer task. Section~\ref{sec:discussion} examines the incomplete migrations and caller incompatibilities behind these outcomes.

Terra makes fewer model calls and costs less, while the average elapsed time is 24.9 minutes for Gemini and 27.8 for Terra. Gemini reaches the cost threshold in eight runs and is stuck in one. Four cost-limited runs still resolve because their patches are complete when the gateway refuses the next request.

\begin{table}[t]
\centering
\vspace{-6pt}
\caption{Similarity to the developer's Kotlin, file mean (median). Shared-file rows compare the same targets.}
\label{tab:sim}
\begin{tabular}{@{}lrr@{}}
\toprule
Measure & Gemini & Terra \\
\midrule
Token / AST pairs & 133 / 127 & 120 / 115 \\
Token edit similarity & 0.60 (0.53) & 0.53 (0.43) \\
Token 4-gram overlap & 0.51 (0.43) & 0.41 (0.33) \\
AST node-type similarity & 0.67 (0.56) & 0.60 (0.53) \\
Java token edit similarity, mean & 0.37 & 0.36 \\
\midrule
Shared files, token edit ($n=112$) & 0.57 (0.44) & 0.53 (0.43) \\
Shared files, AST ($n=106$) & 0.64 (0.56) & 0.60 (0.53) \\
\bottomrule
\end{tabular}
\vspace{-12pt}
\end{table}

\rqsummary{RQ1}{Gemini resolves 25 of 31 tasks (80.6\%) for \$38.85 in total model cost. Per task, it averages \$1.25, 131 model calls, and 24.9 minutes of agent time. Terra resolves 26 of 31 tasks (83.9\%) for \$4.73 in total. Per task, it averages \$0.15, 31 model calls, and 27.8 minutes.}

\subsection{RQ2. Similarity and idiomaticity indicators}

After dropping references with no tokens after preprocessing, we compare 133 Gemini and 120 Terra files with the developer's Kotlin. AST analysis retains 127 and 115 parseable pairs. Table~\ref{tab:sim} reports both these sets and the shared files converted by both models.

Both models move closer to the developer's Kotlin than the original Java. Gemini remains closer on shared files under both token and AST metrics. Agent files are usually longer than the references, with median token-length ratios of 1.11 for Gemini and 1.15 for Terra.

\begin{figure}[t]
\centering
\vspace{-6pt}
\setlength{\abovecaptionskip}{0pt}
\includegraphics[width=\columnwidth,trim=0 17pt 0 0,clip]{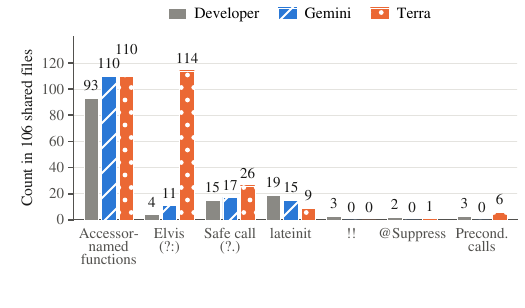}
\caption{Kotlin construct counts over 106 files converted by both models, with all three versions parseable.}
\label{fig:idioms}
\vspace{-10pt}
\end{figure}

Figure~\ref{fig:idioms} compares Kotlin usage on the 106 shared parseable files. Terra uses the Elvis operator 114 times, Gemini 11, and the developers 4. Neither model uses \texttt{!!}. Both generate 110 accessor-named functions against the developers' 93. Gemini and Terra use fewer \texttt{lateinit} declarations (15 and 9 versus 19) and \texttt{@Suppress} annotations (0 and 1 versus 2) than the developers. The precondition call counts are 0 for Gemini, 6 for Terra, and 3 for the developers.

Terra resolves one more task despite lower reference similarity. These metrics measure resemblance to one implementation. Exact matches also cannot establish whether an agent derived the code or recalled it from training~\cite{riddell2024contamination,carlini2023memorization}. We find 12 exact AST node-type sequence matches for Gemini and three for Terra, with 12 of these 15 model--file comparisons involving files of at most 50 tokens.

\rqsummary{RQ2}{On 112 shared files, mean token edit similarity to developer Kotlin is 0.57 for Gemini and 0.53 for Terra. Across 106 shared parseable files, both models use more accessor-named functions and fewer \texttt{lateinit} declarations and \texttt{@Suppress} annotations than the developers. Terra uses more Elvis operators and precondition calls.}

\section{Discussion}
\label{sec:discussion}

\textbf{Migration completion and compatibility.} Six patches compile and preserve the tests while converting at most one target file. In opentelemetry-android PR~1600, Terra adds Java characterization tests but converts none of the three targets. The original Java still supplies their behavior. Other patches break callers. Gemini replaces a Java record with a Kotlin data class in medTimer PR~1279, leaving record-style accessor calls uncompilable. In prison-api PR~2602 for Gemini and PR~2622 for Terra, the main code builds but existing Kotlin tests no longer compile.

\textbf{Validation of agent-written tests.} Every run adds tests, totaling 63 files for Gemini and 85 for Terra. In the separate k-random PR~86 pilot, four assertions assigning null to properties stop compiling after migration to non-null Kotlin types. The agent deletes them and then passes its tests. Both implementations reject null, but their exception behavior was not independently compared. Validating characterization tests against Java and freezing them before conversion would prevent such revisions. This safeguard was not independently enforced. Replay against both versions is needed to assess whether the tests detect behavioral changes.

\section{Related Work}
\label{sec:related}

\textbf{Migration benchmarks.} JMigBench~\cite{jmigbench} evaluates Java~8-to-11 migration on 45 curated synthetic function pairs using CodeBLEU and deprecated-keyword removal, without executing the outputs. MigrationBench~\cite{migrationbench} evaluates Java-version upgrades in Maven repositories through builds, tests, and preservation checks. J2KMigBench evaluates in-place Java-to-Kotlin conversion against existing tests and the developers' Kotlin.

\textbf{Migration tools and planning.} JetBrains' VS Code extension uses LLMs to suggest conversions one Java file at a time, with a developer in the loop~\cite{jetbrains2026vscode}. MigrationExp learns from past migrations to rank which files to migrate next~\cite{Mateus_2023}. Our PR-derived tasks specify the target Java--Kotlin pairs and can require multiple file conversions within the same repository. We evaluate the agent's submitted patch through independent build, test, and completion checks.

\textbf{Evaluation and task specifications.} Pan et al.~\cite{Pan_2024} identify 15 categories of translation bugs. Rafiei Oskooei et al.~\cite{manyshot} distinguish compilation from runtime and output agreement across 90,000 translations, showing that similarity and execution respond differently to example count. MobileDev-Bench~\cite{mobiledevbench} includes Android repositories that use Kotlin alongside Java. Our task descriptions follow SWE-Bench Pro's separation of problem statements, requirements, and interfaces~\cite{swebenchpro}.

\section{Threats to Validity}
\label{sec:threats}

\textbf{Internal validity.} Each model has one run per task, so results may vary across runs. Build-file edits are flagged without automatic rejection, although none of the 62 patches changes build files or existing tests.

\textbf{Construct validity.} Preserving the stable baseline tests establishes neither behavioral equivalence nor test adequacy. Similarity measures resemblance to one developer implementation, not correctness, and covers only converted files (parseable ones for AST). Kotlin construct counts depend on the surrounding code and cannot alone establish idiomaticity.

\textbf{External validity.} Results cover six repositories and two models under one agent configuration. Environment checks favor reproducible builds and observable tests. Isolation during evaluation cannot rule out prior exposure to public migration PRs.

\section{Conclusion and Future Work}
\label{sec:conclusion}

We introduced J2KMigBench to evaluate in-place Java-to-Kotlin migration using real pull requests, offline execution, and developer references. Gemini~3.8 Flash resolves 25 of 31 tasks and GPT-6.1 Terra resolves 26. Six incomplete patches pass builds and tests, making conversion completion a necessary separate check. Gemini's files are closer to the references, while Terra has lower model cost. Idiomaticity checks identify differences in null handling and accessor use that need review against source behavior and API requirements.

\textbf{Future work.} In an extended version of this paper, we will add more executable migration tasks and evaluate more models. We will also assess test adequacy through independent test augmentation and replay, and systematically analyze agent trajectories.

\bibliographystyle{IEEEtran}
\bibliography{references}

\end{document}